\documentclass[preprint,12pt]{elsarticle}

\usepackage{amssymb}
\usepackage{amsmath}

\usepackage{enumitem}

\usepackage{tikz}
\usetikzlibrary{arrows.meta,positioning,calc,fit,decorations.pathreplacing}
\tikzset{
  vtx/.style={
    circle,
    draw,
    fill=white,
    inner sep=0pt,
    minimum size=4.5pt
  },
  forced/.style={
    rectangle,
    draw,
    fill=black,
    inner sep=0pt,
    minimum size=4.5pt
  },
  terminal/.style={
    rectangle,
    double,
    draw,
    fill=white,
    inner sep=0pt,
    minimum size=5.5pt
  },
  gedge/.style={
    draw,
    line width=0.4pt
  },
  every node/.style={
    font=\scriptsize
  }
}

\usepackage[most]{tcolorbox}

\newtheorem{thm}{Theorem}
\newtheorem{lem}[thm]{Lemma}
\newtheorem{cor}[thm]{Corollary}
\newdefinition{rmk}{Remark}
\newdefinition{obs}{Observation}
\newproof{pf}{Proof}
\newproof{pot}{Proof of Theorem \ref{thm2}}

\usepackage{cleveref}
\Crefname{thm}{Theorem}{Theorems}
\crefname{cor}{Corollary}{Corollaries}
\Crefname{cor}{Corollary}{Corollaries}
\crefname{obs}{Observation}{Observations}
\Crefname{obs}{Observation}{Observations}
\crefname{lem}{Lemma}{Lemmas}
\Crefname{lem}{Lemma}{Lemmas}
\crefname{figure}{Figure}{Figures}
\Crefname{figure}{Figure}{Figures}

\usepackage{booktabs} 

\newcommand{\problemdef}[3]{
    \medskip
    \noindent
    \begin{minipage}{\linewidth} 
        \hrule height 0.8pt
        \vspace{3pt}
        \noindent \textbf{#1}
        \begin{description}[
            leftmargin=1.5em,         
            labelsep=0.5em,             
            nosep,                    
            after=\vspace{3pt},       
            font=\normalfont\itshape  
        ]
            \item[Instance:] #2
            \item[Question:] #3
        \end{description}
        \hrule height 0.8pt
    \end{minipage}
    \smallskip
}

\journal{}

\begin{document}

\begin{frontmatter}


\title{NP-hardness of the $L(2,1)$-labeling problem on unit disk graphs\tnoteref{t1}}
\tnotetext[t1]{A preliminary version of this paper was presented at CCCG 2026. The present version contains a revised and complete proof of the main result, including a new geometric realization of the reduction.}

\author{Hirotaka Ono} 

\affiliation{organization={Nagoya University},
            addressline={Furo-cho, Chikusa-ku}, 
            city={Nagoya},
            postcode={464-8601}, 
            state={Aichi},
            country={Japan}}

\begin{abstract}
The $L(2,1)$-labeling problem is a classical distance-constrained labeling problem motivated by frequency assignment.  Although several polynomial-time approximation algorithms are known for unit disk graphs, the computational complexity of the problem on this graph class has remained open.
We prove that deciding whether a represented unit disk graph admits a
$4$-$L(2,1)$-labeling is NP-complete.  This gives, to the best of our
knowledge, the first NP-hardness result for $L(2,1)$-labeling on unit
disk graphs, even when a unit disk representation is part of the input.
In fact, NP-completeness holds even for subcubic grid
graphs, and hence for subcubic bipartite penny graphs.
\end{abstract}




\end{frontmatter}


\thispagestyle{empty}

\section{Introduction}
Distance-constrained graph labelings are motivated by frequency
assignment problems~\cite{hale,roberts}.  In such applications, vertices represent
transmitters and labels represent frequencies; nearby transmitters must
receive sufficiently separated frequencies in order to avoid
interference.  An $L(2,1)$-labeling captures one of the standard forms
of this requirement~\cite{GY92}.  It assigns nonnegative integers to the vertices of
a graph so that adjacent vertices receive labels differing by at least
two, and vertices at distance two receive distinct labels. 
In the notation $L(2,1)$, the parameter $2$ refers to adjacent
vertices, and the parameter $1$ refers to vertices at distance two.
A $k$-$L(2,1)$-labeling is an $L(2,1)$-labeling using only labels
$\{0,1,\ldots,k\}$. The corresponding decision problem asks whether such a labeling exists
for a given graph and a given bound $k$.

From the viewpoint of channel assignment in wireless networks,
it is natural to restrict attention to disk graphs and unit disk graphs.
Fiala et al.~\cite{UDG} proposed two polynomial-time approximation
algorithms for $L(2,1)$-labeling of unit disk graphs, with ratios at most
$12$ and $10.67$, respectively, depending on whether a geometric representation is used.
Chybowska-Sok\'{o}\l\ et al.~\cite{CHYBOWSKASOKOL} later showed that a slight modification of
the representation-free RDL algorithm achieves approximation ratio at most
$8.55$. 
For the case where a geometric representation is given,
Ono and Yamanaka~\cite{DBLP:journals/dam/OnoY23} further improved the
approximation ratio to $8$.

Interestingly, although the $L(2,1)$-labeling problem has been studied
for more than thirty years since the work of Griggs and Yeh~\cite{GY92}, and
although approximation algorithms for unit disk graphs have been known
for more than twenty years since the work of Fiala et al.~\cite{UDG}, the
computational complexity of the $L(2,1)$-labeling problem on unit disk
graphs has remained open.

\subsection{Related work} 
In general, $L(h,k)$-labelings of a graph
$G$ are defined for arbitrary nonnegative integers $h$ and $k$, as an
assignment of nonnegative integers to $V(G)$ such that adjacent vertices
receive labels at least $h$ apart and vertices connected by a path of
length $2$ receive labels at least $k$ apart. This problem is one of the
generalizations of the vertex coloring problem since the
$L(h,0)$-labeling problem is equivalent to it, where $h\ge 1$. Therefore, we can hardly
expect the $L(h,k)$-labeling problem to be tractable.  In fact,
$L(1,1)$-labeling problems are known to be NP-hard~{\cite{mccormick1983optimal}}, {and the $L(1,1)$-labeling problem remains NP-hard even for unit disk graphs~\cite{sen1997new}}. 
{Among infinite settings of $L(h,k)$, $L(2,1)$-labelings are the most popular setting, and many papers derive reasonable upper bounds on the minimum
span of an $L(2,1)$-labeling. We can find many related results on $L(h,k)$-labelings in comprehensive surveys by Calamoneri \cite{hk1} and Yeh \cite{hk2}. 

There are also many studies about the $L(2,1)$-labeling problem from the algorithmic point of view~\cite{IJNC85}. 
It is known to be NP-hard for general graphs~\cite{GY92}, and it remains NP-hard for some restricted classes of graphs, such as planar, bipartite, chordal graphs~\cite{chordal}, and graphs of treewidth $2$ \cite{treewidth}. 
In contrast, only a few graph classes are known to have polynomial-time algorithms for this problem. For example, outerplanar graphs and their subclasses (e.g., trees) are such a few polynomially solvable classes~\cite{tree2,koller}. 

\subsection{Our result}
This paper gives, to the best of our knowledge, the first NP-hardness
result for $L(2,1)$-labeling on unit disk graphs, even when a unit disk representation is given.
\begin{thm}\label{thm:main}
Deciding whether a represented unit disk graph admits a
$4$-$L(2,1)$-labeling is NP-complete.
\end{thm}
In fact, our hardness result holds even for induced
subgraphs of the square grid with maximum degree three,
and thus for bipartite penny graphs with maximum degree
three.

In approximation algorithms for $L(2,1)$-labeling, the objective is
usually the range of labels, namely $k+1$ when the maximum label is $k$.
\Cref{thm:main} immediately implies the following gap.

\begin{cor}
It is NP-hard to approximate the optimal range of $L(2,1)$-labeling
on represented unit disk graphs within any factor smaller than $6/5$.
\end{cor}

Our result provides a hardness counterpart to the existing
approximation results for unit disk graphs.

\section{Preliminaries}\label{preliminaries}
An $L(2,1)$-labeling of a graph $G$ is an assignment
$\varphi:V(G)\to \mathbb{Z}_{\ge 0}$ such that $|\varphi(u)-\varphi(v)|\ge 2$ 
whenever $uv\in E(G)$, and $|\varphi(u)-\varphi(v)|\ge 1$
whenever $\operatorname{dist}_G(u,v)=2$.  A
$k$-$L(2,1)$-labeling is an $L(2,1)$-labeling
$\varphi:V(G)\to\{0,1,\ldots,k\}$.
The decision problem studied in this paper asks, given a represented
unit disk graph $G$, whether $G$ admits a $4$-$L(2,1)$-labeling.

A unit disk representation of a graph $G$ assigns a point
$p_v\in\mathbb{R}^2$ to each vertex $v\in V(G)$ such that, for any two
distinct vertices $u,v\in V(G)$, $uv\in E(G)$ if and only if $\|p_u-p_v\|\le 1.$
A graph together with such a representation is called a
\emph{represented unit disk graph}. 
In this paper, the representation is part of the input.  Thus, we do not
consider the recognition problem for unit disk graphs; all reductions construct both the graph and its unit disk representation.
For computational purposes, we assume that all
input coordinates are rational numbers encoded
in binary.

\section{Graph Reduction}
\subsection{Source problem}\label{sec:LP3SAT}
We prove \Cref{thm:main} by a reduction from a restricted variant of
\textsc{Linked Planar 3-SAT}~\cite{DBLP:journals/dmtcs/Pilz19}.
Let $\Phi$ be a CNF formula whose clauses have two or three literals,
and let $G_\Phi$ be its variable-clause incidence graph.

A \emph{clause-variable cycle} is a cycle $\kappa$ whose vertex set is
$V(G_\Phi)$, such that all variable vertices occur consecutively on
$\kappa$ and all clause vertices occur consecutively on $\kappa$.
If an incidence edge coincides with an edge of $\kappa$,
we treat them as distinct parallel edges.
The edges of $\kappa$ need not belong to $G_\Phi$.
We say that $(\Phi,\kappa)$ is \emph{sided linked planar} if
$G_\Phi\cup\kappa$ admits a planar embedding in which every incidence
edge corresponding to a positive literal is drawn in the interior of
$\kappa$, and every incidence edge corresponding to a negative literal
is drawn in the exterior of $\kappa$.

We use the following restriction.

\problemdef{\textsc{Sided Linked Planar 3-SAT-3}}
{
A CNF formula $\Phi$ in which every clause has
two or three literals on distinct variables and
every variable occurs in at most three clauses,
together with a
clause-variable cycle $\kappa$ and a planar embedding of
$G_\Phi\cup\kappa$ witnessing that $(\Phi,\kappa)$ is sided linked
planar.}
{Is $\Phi$ satisfiable?}

Pilz~\cite{DBLP:journals/dmtcs/Pilz19} shows that this problem remains NP-complete.
More precisely, his Theorem~10 gives the sided embedding and the
bound of three occurrences per variable.  Its reduction uses
two-literal clauses in addition to three-literal clauses.
For convenience, we include such a planar embedding in the input.
Pilz's reduction constructs the embedding explicitly, so this
strengthening of the input does not affect NP-hardness.
Only its combinatorial embedding is used; no geometric coordinates are assumed.
We may assume that the variables in each clause are distinct, since repeated literals and tautological clauses can be eliminated, followed by unit propagation if necessary.

For later use, cut $\kappa$ between its clause and variable segments
and fix the resulting boundary order as $C_1,\ldots,C_m,x_1,\ldots,x_n.$
For incidences of the same sign, planarity and sidedness imply that
their endpoints do not alternate in this order.  In particular, if
$C_i x_j$ and $C_k x_\ell$ are incidences of the same sign and
$i<k$, then $j\geq \ell$.
This is the structural property that will allow us in \Cref{sec:const_correct} to
place the clause and variable modules along a common horizontal
reference axis and route positive and negative incidences on opposite
sides.

We first construct the graph $H_\Phi$ and prove the correctness
of the reduction. We then show how this sided embedding is used to
realize $H_\Phi$ as a unit disk graph.


\subsection{Gadgets}\label{sec:gadget}
This subsection introduces the gadgets used in the first step.
We first confirm the following observation~\cite{GY92}. 
\begin{obs}\label{obs:degree-three}
Let $v$ be a vertex of degree three in a graph $G$.
In every $4$-$L(2,1)$-labeling of $G$, if the three neighbors of $v$
are pairwise at distance two through $v$, then $\varphi(v)\in\{0,4\}$.
\end{obs}
A \emph{private leaf} of a vertex $v$ is a pendant vertex adjacent only
to $v$. In our construction, private leaves are attached only for the
purpose of making selected vertices have degree three. We call a vertex
\emph{forced} if it has degree three and its three neighbors are pairwise
at distance two through it. By Observation \ref{obs:degree-three}, every
forced vertex receives a label in $\{0,4\}$ in any
$4$-$L(2,1)$-labeling.

In the following explanation, a vertex of a gadget that is intended to be identified with, or connected
to, a vertex of another gadget is called a \emph{terminal}.
For a gadget with forced terminals, a
\emph{boundary labeling} means an assignment of labels in $\{0,4\}$ to
those terminals.

The following subsections introduce several gadgets. 
Within the gadgets, a path with four vertices serves as a building block. 
We have the following lemma. 
\begin{lem}[\cite{EHN10}]\label[lemma]{lem:P4}
Let $G_4$ be the path $u-a_u-a_v-v$. 
Assume that $\varphi(u),\varphi(v)\in\{0,4\}$. 
Then the possible pairs $(\varphi(a_u),\varphi(a_v))$ in a
$4$-$L(2,1)$-labeling of $G_4$ are exactly as shown in Table~\ref{tab:P4}.
\end{lem}
\begin{table}[h]
\centering
\caption{Possible labels of the internal vertices of $G_4$.}
\label{tab:P4}
\begin{tabular}{c|c|c}
$\varphi(u)$ & $\varphi(v)$ & possible pairs $(\varphi(a_u),\varphi(a_v))$ \\
\hline
$0$ & $0$ & $(2,4),(4,2)$ \\
$4$ & $4$ & $(0,2),(2,0)$ \\
$4$ & $0$ & $(1,3)$ \\
$0$ & $4$ & $(3,1)$ 
\end{tabular}
\end{table}



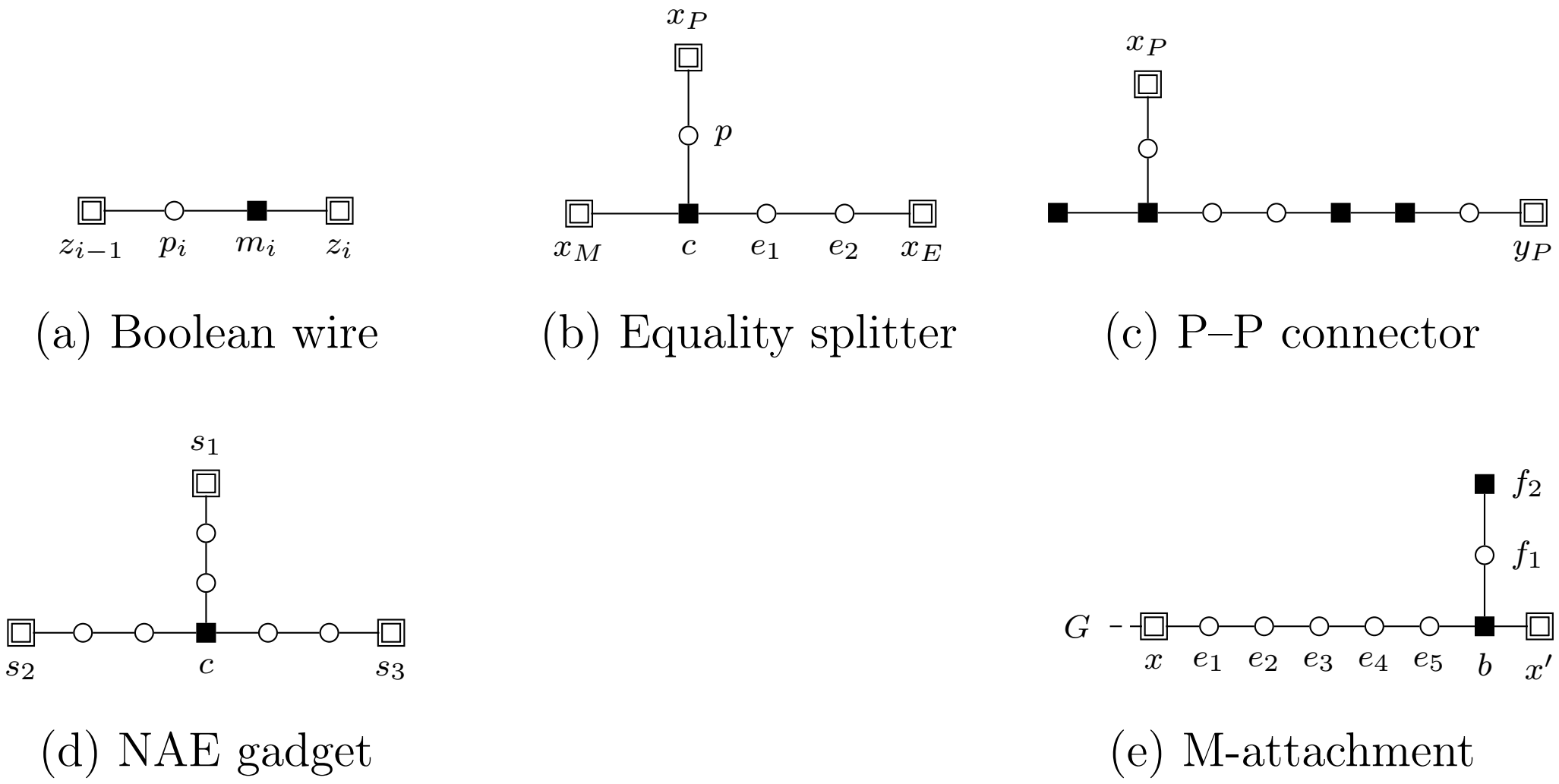
\begin{figure*}[t]
\centering

\begin{minipage}[t]{0.31\textwidth}
\centering
\begin{tikzpicture}[x=0.72cm,y=0.72cm]
  \node[terminal,label=below:$z_{i-1}$] (z0a) at (0,1.35) {};
  \node[vtx,label=below:$p_i$]          (pa)  at (1,1.35) {};
  \node[forced,label=below:$m_i$]       (ma)  at (2,1.35) {};
  \node[terminal,label=below:$z_i$]     (z1a) at (3,1.35) {};
  \draw[gedge] (z0a)--(pa)--(ma)--(z1a);

\end{tikzpicture}

\smallskip
(a) Boolean wire
\end{minipage}
\hfill
\begin{minipage}[t]{0.31\textwidth}
\centering
\begin{tikzpicture}[x=0.68cm,y=0.68cm]
  \node[forced,label=below:$c$] (c) at (0,0) {};

  \node[terminal,label=below:$x_M$] (xm) at (-1.4,0) {};
  \draw[gedge] (xm)--(c);

  \node[vtx,label=right:$p$] (p) at (0,1) {};
  \node[terminal,label=above:$x_P$] (xp) at (0,2) {};
  \draw[gedge] (c)--(p)--(xp);

  \node[vtx,label=below:$e_1$] (e1) at (1,0) {};
  \node[vtx,label=below:$e_2$] (e2) at (2,0) {};
  \node[terminal,label=below:$x_E$] (xe) at (3,0) {};
  \draw[gedge] (c)--(e1)--(e2)--(xe);
\end{tikzpicture}

\smallskip
(b) Equality splitter
\end{minipage}
\hfill
\begin{minipage}[t]{0.31\textwidth}
\centering
\begin{tikzpicture}[x=0.56cm,y=0.56cm]
  \node[forced] (c) at (0,0) {};

  \node[forced] (xm) at (-1.4,0) {};
  \draw[gedge] (xm)--(c);

  \node[vtx] (p) at (0,1) {};
  \node[terminal,label=above:$x_P$] (xp) at (0,2) {};
  \draw[gedge] (c)--(p)--(xp);

  \node[vtx] (e1) at (1,0) {};
  \node[vtx] (e2) at (2,0) {};
  \node[forced] (xe) at (3,0) {};
  \draw[gedge] (c)--(e1)--(e2)--(xe);

  \node[forced] (mp) at (4,0) {};
  \node[vtx]    (pp) at (5,0) {};
  \node[terminal,label=below:$y_P$] (yp) at (6,0) {};
  \draw[gedge] (xe)--(mp)--(pp)--(yp);
\end{tikzpicture}

\smallskip
(c) P--P connector
\end{minipage}

\vspace{1.2em}

\begin{minipage}[t]{0.31\textwidth}
\centering
\begin{tikzpicture}[x=0.62cm,y=0.62cm]
  \node[forced,label=below:$c$] (c) at (0,0) {};

  \node[vtx] (v1) at (0,0.7) {};
  \node[vtx] (u1) at (0,1.4) {};
  \node[terminal,label=above:$s_1$] (s1) at (0,2.1) {};
  \draw[gedge] (c)--(v1)--(u1)--(s1);

  \node[vtx] (v2) at (-0.87,0) {};
  \node[vtx] (u2) at (-1.73,0) {};
  \node[terminal,label=below:$s_2$] (s2) at (-2.60,0) {};
  \draw[gedge] (c)--(v2)--(u2)--(s2);

  \node[vtx] (v3) at (0.87,0) {};
  \node[vtx] (u3) at (1.73,0) {};
  \node[terminal,label=below:$s_3$] (s3) at (2.60,0) {};
  \draw[gedge] (c)--(v3)--(u3)--(s3);
\end{tikzpicture}

\smallskip
(d) NAE gadget
\end{minipage}
\hfill
\begin{minipage}[t]{0.31\textwidth}
\centering
\begin{tikzpicture}[x=0.48cm,y=0.62cm]
  \node[terminal,label=below:$x$] (x) at (0,0) {};

  \node[vtx,label=below:$e_1$] (e1) at (1,0) {};
  \node[vtx,label=below:$e_2$] (e2) at (2,0) {};
  \node[vtx,label=below:$e_3$] (e3) at (3,0) {};
  \node[vtx,label=below:$e_4$] (e4) at (4,0) {};
  \node[vtx,label=below:$e_5$] (e5) at (5,0) {};
  \node[forced,label=below:$b$] (b) at (6,0) {};
  \node[terminal,label=below:$x'$] (xp) at (7,0) {};

  \draw[gedge] (x)--(e1)--(e2)--(e3)--(e4)--(e5)--(b)--(xp);

  \node[vtx,label=right:$f_1$] (f1) at (6,1) {};
  \node[forced,label=right:$f_2$] (f2) at (6,2) {};
  \draw[gedge] (b)--(f1)--(f2);

  \draw[densely dashed] (x) -- ++(-0.8,0);
  \node[anchor=east] at (-0.85,0) {$G$};
\end{tikzpicture}

\smallskip
(e) M-attachment
\end{minipage}

\caption{Basic gadgets used in the graph reduction.
Filled squares denote internal forced vertices, double squares denote exposed forced terminals, and ordinary vertices are shown as circles.
Private leaves are omitted.
(a) A Boolean wire for an identity connection.
(b) The equality splitter.
(c) A P--P connector.
(d) The NAE gadget.
(e) An M-attachment.}
\label{fig:basic-gadgets}
\end{figure*}

The basic gadgets used below are shown in \Cref{fig:basic-gadgets}.

\subsubsection{Equality gadgets and typed interfaces}
\label{subsec:typed-equality}

For two forced terminals $u$ and $v$, a \emph{Boolean wire}
of length $r$ consists of vertices $z_0=u,z_1,\ldots,z_r=v$
and, for each $i=1,\ldots,r$, a path $z_{i-1}-p_i-m_i-z_i.$
The vertices $z_0,\ldots,z_r,m_1,\ldots,m_r$ are forced.

\begin{lem}
\label[lemma]{lem:equality-wire}
A boundary labeling of a Boolean wire extends if and only if
$\varphi(u)=\varphi(v).$
Moreover, writing this common value as $t\in\{0,4\}$, for every
$i=1,\ldots,r$ we have
$\varphi(p_i)=2$ and $\varphi(m_i)=4-t.$
\end{lem}

\begin{pf}
Apply Lemma \ref{lem:P4} to each path $z_{i-1}-p_i-m_i-z_i$.
Since $m_i$ is forced, Table~\ref{tab:P4} implies that an extension
exists exactly when $\varphi(z_{i-1})=\varphi(z_i)$; in that case
$\varphi(p_i)=2$ and $\varphi(m_i)=4-\varphi(z_{i-1})$.
Thus, all $z_i$ must receive the same label. Conversely, if
$\varphi(u)=\varphi(v)$, assigning this common label to all $z_i$ and
the above labels to each $p_i,m_i$ gives a valid extension. \qed
\end{pf}


The preceding labeling also determines the local behavior at the two
ends of a Boolean wire.  At the left endpoint $u=z_0$, the unique
neighbor other than its private leaves is $p_1$, whose label is $2$.
At the right endpoint $v=z_r$, the corresponding neighbor is $m_r$,
whose label is $4-t$.
We call these two endpoint types $P$ and $M$, respectively.
Thus a Boolean wire has endpoint types $P$--$M$
(or $M$--$P$ when read in the opposite direction).
More generally, we call a forced terminal of value
$t\in\{0,4\}$ $P$-type if its unique neighbor other than
its private leaves has label $2$, and $M$-type if that
neighbor has label $4-t$.

For later compositions, we also need identity connections whose
two endpoint types are the same.
We next introduce an equality splitter $Y(x_P,x_M,x_E)$.
It has three forced terminals $x_P,x_M,x_E$ and a center $c$,
with $c-x_M,
  c-p-x_P,
  c-e_1-e_2-x_E.$
The subscripts indicate their intended roles: $x_P$ and $x_M$
provide $P$- and $M$-type interfaces, respectively, while
$x_E$ is an extension terminal.
\begin{lem}
\label[lemma]{lem:equality-splitter}
A boundary labeling of $Y(x_P,x_M,x_E)$ extends if and only if
$\varphi(x_P)$ $=\varphi(x_M)=\varphi(x_E).$
Moreover, $x_P$ is $P$-type and $x_M$ is $M$-type.
\end{lem}

\begin{pf}
Recall that $x_P,x_M,x_E$ are forced terminals, and hence their labels
belong to $\{0,4\}$ under a boundary labeling.
Since $c$ has three neighbors $x_M,p,e_1$, which are pairwise at
distance two, \Cref{obs:degree-three} implies that
$\varphi(c)\in\{0,4\}$.
By symmetry, suppose that $\varphi(c)=0$.
Since $x_M$ is forced and adjacent to $c$, we have
$\varphi(x_M)=4$.
Also, the path $c-p-x_P$ forces
$\varphi(x_P)=4$ and $\varphi(p)=2$.

Now consider $e_1$.
Since $e_1$ is adjacent to $c$ and is at distance two from both
$x_M$ and $p$, we have $\varphi(e_1)=3$.
Then \Cref{lem:P4}, applied to the path $c-e_1-e_2-x_E$, gives
$\varphi(x_E)=4$ and $\varphi(e_2)=1$.
Thus $\varphi(c)=0$ forces
$\varphi(x_P)=\varphi(x_M)=\varphi(x_E)=4.$
Conversely, these labels together with
$\varphi(p)=2$, $\varphi(e_1)=3$, and $\varphi(e_2)=1$
satisfy all distance-one and distance-two constraints.
Complementing all labels gives the case $\varphi(c)=4$. \qed
\end{pf}


Using the equality splitter, we construct a $P$--$P$ connector
by appending a length-one Boolean wire from $y_P$ to $x_E$,
namely $x_E-m'-p'-y_P$, where $m'$ and $y_P$ are forced,
and exposing $x_P$ and $y_P$ as the two terminals.

\begin{lem}
\label[lemma]{lem:typed-equality}
The $P$--$P$ connector has two $P$-type terminals, and a boundary
labeling extends if and only if their labels are equal.
\end{lem}

\begin{pf}
For the $P$--$P$ connector, suppose $\varphi(x_P)=0$.
The splitter is then forced to have
\[
(x_P,p,c,x_M,e_1,e_2,x_E)
=(0,2,4,0,1,3,0).
\]
The appended path has
$(x_E,m',p',y_P)=(0,4,2,0)$.
Thus $\varphi(x_P)=\varphi(y_P)=0$, and the connector-side neighbor
has label $2$ at both ends.
Complementation gives the case
$\varphi(x_P)=\varphi(y_P)=4$.
\qed

\end{pf}

In composing gadgets, we identify a $P$-type terminal with an $M$-type terminal of the same label, replacing their private leaves by a single private leaf. 
The two nonprivate neighbors then have distinct labels, and the labeling extends to the remaining private leaf.
Thus, two terminals of opposite types can be connected by a Boolean wire, while two M-type terminals can be connected by a $P$--$P$ connector and two Boolean wires.
These two kinds of equality connections suffice for our reduction.

\subsubsection{A not-all-equal gadget}

We next introduce a simple gadget realizing the ternary
not-all-equal relation.
Let $N(s_1,s_2,s_3)$ consist of a center vertex $c$ and,
for each $i\in\{1,2,3\}$, a path $s_i-u_i-v_i-c.$
Each $s_i$ is made forced by two private leaves.
The vertices $u_i$ and $v_i$ will be referred to as the
terminal-side and center-side vertices of the $i$th leg,
respectively.
Since $c$ has degree three, \Cref{obs:degree-three}
implies that $\varphi(c)\in\{0,4\}$.

\begin{lem}\label[lemma]{lem:NAE}
A boundary labeling of $s_1,s_2,s_3$ extends to
$N(s_1,s_2,s_3)$ if and only if the three labels are not all equal.
Thus $N$ realizes $\mathrm{NAE}(s_1,s_2,s_3).$
\end{lem}

\begin{pf}
Apply Lemma~\ref{lem:P4} to each path
$s_i-u_i-v_i-c$.
Suppose first that $\varphi(c)=0$.
If $\varphi(s_i)=0$, then $(\varphi(u_i),\varphi(v_i)) \in\{(2,4),(4,2)\},$
whereas if $\varphi(s_i)=4$, then $(\varphi(u_i),\varphi(v_i))=(1,3).$
The three vertices $v_1,v_2,v_3$ are pairwise at distance two
through $c$, and hence must receive distinct labels.
Thus the three terminals cannot all have label $0$ or all have
label $4$.

Conversely, if exactly one terminal has label $4$, choose
$\varphi(c)=0$.  On the two legs whose terminals have label $0$,
use the two possibilities $(2,4)$ and $(4,2)$, and on the
remaining leg, whose terminal has label $4$, use $(1,3)$.
This gives three distinct labels at the neighbors of $c$.
Complementing all labels gives the case in which exactly one
terminal has label $0$.
Finally, the two private leaves at each $s_i$ can be assigned the
two remaining labels allowed at that terminal. \qed
\end{pf}

We next introduce a generic attachment for exposing an M-type terminal.
Let $G$ be a gadget containing a forced terminal $x$ with one neighbor
in $G$ and two private leaves. An \emph{M-attachment} at $x$ is obtained
by deleting one of the two private leaves, retaining the other, and
attaching $x-e_1-e_2-e_3-e_4-e_5-b-x', b-f_1-f_2,$
where $f_2$ and $x'$ are made forced by two private leaves each.
We call $x'$ the exported terminal of the attachment.

\begin{lem}
\label[lemma]{lem:boolean_export}
Every labeling of $G$ extends after adding an M-attachment at $x$ and possibly recoloring its private leaves. 
Moreover, every extension satisfies
$\varphi(x')=\varphi(x),$ 
and $x'$ is an M-type terminal.
\end{lem}

\begin{pf}
By complementation, assume $\varphi(b)=4$.
Since $b$ and $f_2$ are forced vertices at distance two,
we obtain $\varphi(f_2)=0,\varphi(f_1)=2.$
Since $x'$ is forced and adjacent to $b$, we also have
$\varphi(x')=0$.
The three neighbors $e_5,f_1,x'$ of $b$ must receive distinct
labels, and hence $\varphi(e_5)=1.$
The edge and distance-two constraints then force $\varphi(e_4)=3,\varphi(e_3)=0.$

Now apply \Cref{lem:P4} to $x-e_1-e_2-e_3.$
If $\varphi(x)=4$, then \Cref{lem:P4} gives
$\varphi(e_2)=3$, contradicting
$\varphi(e_4)=3$ because $e_2$ and $e_4$ are at distance two.
Therefore $  \varphi(x)=\varphi(e_3)=\varphi(x')=0.$
Complementation proves the other case.  Moreover,
$\varphi(b)=4-\varphi(x')$, so $x'$ is $M$-type.

It remains to verify extension of an old labeling.
Let $y$ be the old neighbor of $x$.
For $\varphi(x)=0$, choose
\[
 (\varphi(e_1),\varphi(e_2))
 =
 \begin{cases}
 (4,2),&\varphi(y)=2,\\
 (2,4),&\varphi(y)\in\{3,4\}.
 \end{cases}
\]
The retained private leaf of $x$ receives the remaining label in
$\{2,3,4\}$, and the new private leaves can then be labeled
immediately.
The case $\varphi(x)=4$ follows by complementation. \qed
\end{pf}

Applying the $M$-attachment independently to the three terminals
$s_1,s_2,s_3$ gives an exported NAE gadget with terminals
$s'_1,s'_2,s'_3$.
Its boundary relation is again exactly $\mathrm{NAE}(s'_1,s'_2,s'_3),$
and all three exposed terminals are $M$-type.

\begin{figure*}[t]
\begin{minipage}[t]{0.495\textwidth}
\centering
\begin{tikzpicture}[
x=4.5mm,y=4.5mm,
vtx/.style={
  circle,draw,
  inner sep=0pt,
  minimum size=1.2mm,
  line width=.35pt
},
forced/.style={
  rectangle,draw,fill=black,
  inner sep=0pt,
  minimum size=1.4mm,
  line width=.35pt
},
lab/.style={font=\scriptsize},
terminal/.style={
  rectangle,
  draw,
  fill=black,
  double,
  double distance=.45pt,
  inner sep=0pt,
  minimum size=1.8mm,
  line width=.35pt
},
]

\node[forced,terminal,label={[lab]above:$l$}]  (l)  at (0,0) {};
\node[forced,label={[lab]above:$c_1$}] (c1) at (1,0) {};
\node[vtx,   label={[lab]above:$c_2$}] (c2) at (2,0) {};
\node[forced,label={[lab]below:$c_3$}] (c3) at (3,0) {};
\node[vtx,   label={[lab]above:$c_4$}] (c4) at (4,0) {};
\node[vtx,   label={[lab]above:$c_5$}] (c5) at (5,0) {};
\node[forced,label={[lab]below:$c_6$}] (c6) at (6,0) {};
\node[vtx,   label={[lab]above:$c_7$}] (c7) at (7,0) {};
\node[vtx,   label={[lab]above:$c_8$}] (c8) at (8,0) {};
\node[forced,label={[lab]above:$c_9$}] (c9) at (9,0) {};

\node[vtx,   label={[lab]above:$p$}]    (p10) at (10,0) {};
\node[forced,terminal,label={[lab]above:$r$}] (r) at (11,0) {};

\draw
(l)--(c1)--(c2)--(c3)--(c4)--(c5)--(c6)--(c7)--(c8)--(c9)
--(p10)--(r);

\node[vtx,   label={[lab]right:$z_1$}] (z1) at (6,1) {};
\node[vtx,   label={[lab]right:$z_2$}] (z2) at (6,2) {};
\node[forced,label={[lab]above:$z_3$}] (z3) at (6,3) {};
\node[forced,terminal,label={[lab]right:$z$}] (z) at (7,3) {};

\draw (c6)--(z1)--(z2)--(z3)--(z);

\node[vtx,   label={[lab]left:$a_1$}] (a1) at (3,1) {};
\node[vtx,   label={[lab]left:$a_2$}] (a2) at (3,2) {};
\node[forced,label={[lab]right:$q$}]  (q)  at (3,3) {};

\draw (c3)--(a1)--(a2)--(q);

\node[forced,label={[lab]above:$u_{-1}$}] (um1) at (-1,3) {};
\node[forced,label={[lab]above:$u_0$}]    (u0)  at (0,3) {};
\node[vtx,   label={[lab]above:$u_1$}]    (u1)  at (1,3) {};
\node[vtx,   label={[lab]above:$u_2$}]    (u2)  at (2,3) {};
\node[vtx,   label={[lab]right:$u_3$}]    (u3)  at (3,4) {};
\node[vtx,   label={[lab]right:$u_4$}]    (u4)  at (3,5) {};
\node[forced,label={[lab]above:$v$}]      (v)   at (3,6) {};

\draw
(um1)--(u0)--(u1)--(u2)--(q)--(u3)--(u4)--(v);

\node[vtx,   label={[lab]above:$e_1$}] (e1) at (4,6) {};
\node[vtx,   label={[lab]above:$e_2$}] (e2) at (5,6) {};
\node[vtx,   label={[lab]above:$e_3$}] (e3) at (6,6) {};
\node[vtx,   label={[lab]above:$e_4$}] (e4) at (7,6) {};
\node[vtx,   label={[lab]above:$e_5$}] (e5) at (8,6) {};
\node[forced,label={[lab]below:$b$}]   (b)  at (9,6) {};
\node[forced,terminal,label={[lab]above:$a$}] (a) at (10,6) {};

\draw (v)--(e1)--(e2)--(e3)--(e4)--(e5)--(b)--(a);

\node[vtx,   label={[lab]right:$f_1$}] (f1) at (9,7) {};
\node[forced,label={[lab]right:$f_2$}] (f2) at (9,8) {};
\draw (b)--(f1)--(f2);

\end{tikzpicture}
\smallskip

(a) UU pose
\end{minipage}
\begin{minipage}[t]{0.495\textwidth}
\centering
\begin{tikzpicture}[
x=4.5mm,y=4.5mm,
vtx/.style={
  circle,draw,
  inner sep=0pt,
  minimum size=1.2mm,
  line width=.35pt
},
forced/.style={
  rectangle,draw,fill=black,
  inner sep=0pt,
  minimum size=1.4mm,
  line width=.35pt
},
lab/.style={font=\scriptsize},
terminal/.style={
  rectangle,
  draw,
  fill=black,
  double,
  double distance=.45pt,
  inner sep=0pt,
  minimum size=1.8mm,
  line width=.35pt
},
]

\node[forced,terminal,label={[lab]above:$l$}]  (l)  at (0,0) {};
\node[forced,label={[lab]above:$c_1$}] (c1) at (1,0) {};
\node[vtx,   label={[lab]above:$c_2$}] (c2) at (2,0) {};
\node[forced,label={[lab]above:$c_3$}] (c3) at (3,0) {};
\node[vtx,   label={[lab]above:$c_4$}] (c4) at (4,0) {};
\node[vtx,label={[lab]above:$c_5$}]  (c5) at (5,0) {};
\node[forced,label={[lab]below:$c_6$}] (c6) at (6,0) {};
\node[vtx,label={[lab]above:$c_7$}] (c7) at (7,0) {};
\node[vtx,   label={[lab]above:$c_8$}] (c8) at (8,0) {};
\node[forced,label={[lab]above:$c_9$}] (c9) at (9,0) {};

\node[vtx, label={[lab]above:$p$}]    (p10) at (10,0) {};
\node[forced,terminal,label={[lab]above:$r$}] (r) at (11,0) {};

\draw
(l)--(c1)--(c2)--(c3)--(c4)--(c5)--(c6)--(c7)--(c8)--(c9)
--(p10)--(r);

\node[vtx,   label={[lab]right:$z_1$}] (z1) at (6,1) {};
\node[vtx,   label={[lab]right:$z_2$}] (z2) at (6,2) {};
\node[forced,label={[lab]right:$z_3$}] (z3) at (6,3) {};
\node[forced,terminal,label={[lab]right:$z$}]   (z)  at (6,4) {};

\draw (c6)--(z1)--(z2)--(z3)--(z);

\node[vtx,   label={[lab]left:$a_1$}] (a1) at (3,-1) {};
\node[vtx,   label={[lab]left:$a_2$}] (a2) at (3,-2) {};
\node[forced,label={[lab]below:$q$}] (q) at (3,-3) {};

\draw (c3)--(a1)--(a2)--(q);

\node[forced,label={[lab]below:$u_{-1}$}] (um1) at (-1,-3) {};
\node[forced,label={[lab]below:$u_0$}]    (u0)  at (0,-3) {};
\node[vtx,   label={[lab]below:$u_1$}]    (u1)  at (1,-3) {};
\node[vtx,   label={[lab]below:$u_2$}]    (u2)  at (2,-3) {};
\node[vtx,   label={[lab]below:$u_3$}]    (u3)  at (4,-3) {};
\node[vtx,   label={[lab]below:$u_4$}]    (u4)  at (5,-3) {};
\node[forced,label={[lab]below:$v$}]      (v)   at (6,-3) {};

\draw
(um1)--(u0)--(u1)--(u2)--(q)--(u3)--(u4)--(v);

\node[vtx,   label={[lab]above:$e_1$}] (e1) at (7,-3) {};
\node[vtx,   label={[lab]above:$e_2$}] (e2) at (8,-3) {};
\node[vtx,   label={[lab]above:$e_3$}] (e3) at (9,-3) {};
\node[vtx,   label={[lab]above:$e_4$}] (e4) at (10,-3) {};
\node[vtx,   label={[lab]above:$e_5$}] (e5) at (11,-3) {};
\node[forced,label={[lab]above:$b$}]   (b)  at (12,-3) {};
\node[forced,terminal,label={[lab]above:$a$}]   (a)  at (13,-3) {};

\draw (v)--(e1)--(e2)--(e3)--(e4)--(e5)--(b)--(a);

\node[vtx,   label={[lab]right:$f_1$}] (f1) at (12,-4) {};
\node[forced,label={[lab]right:$f_2$}] (f2) at (12,-5) {};
\draw (b)--(f1)--(f2);
\end{tikzpicture}
\smallskip

(b) UD pose
\end{minipage}

\caption{
Two representative geometric poses of the implication gadget:
(a) UU and (b) UD. Filled squares denote forced vertices and
double squares indicate the four external terminals.
Private leaves are omitted for readability.
}
\label{fig:implication-gadget}
\end{figure*}

\subsubsection{An implication gadget}
We next construct an implication gadget with two carrier terminals
$l,r$ and two logical terminals $z,a$.  When this gadget is used
inside a clause module, the two logical branches must leave the
carrier on prescribed sides.  We therefore use four geometric
poses of the same abstract gadget.  In a pose $XY$, where
$X,Y\in\{U,D\}$, $X$ and $Y$ indicate whether the $z$- and
$a$-branches, respectively, lie above or below the reference spine.
\Cref{fig:implication-gadget} shows the UU and UD poses; the other two are obtained
by reflection.

For a reference value $\lambda\in\{0,4\}$ and a forced terminal $x$,
define
\[
  \operatorname{val}_{\lambda}(x)=
  \begin{cases}
    0, & \varphi(x)=\lambda,\\
    1, & \varphi(x)=4-\lambda.
  \end{cases}
\]
Thus, $\lambda$ is interpreted as false and $4-\lambda$ as true.

The implication gadget has two carrier terminals $l,r$ and two
logical terminals $z,a$.
Its main spine begins with
\(
  l-c_1-c_2-c_3-c_4-c_5-c_6-c_7-c_8-c_9.
\)
The path $l-c_1-c_2-c_3$ is a Boolean wire of length one,
read from its $M$-type end to its $P$-type end.
At the other end, append the path
\(
  c_9-p-r.
\)
The vertices $l$, $c_9$, and $r$ are made forced by private
leaves.
The vertices $c_3$ and $c_6$ become forced after the two logical
branches described below are attached.

The branch producing $a$ is attached at $c_3$.
Add the paths
\(
  c_3-a_1-a_2-q
\)
and
\(
  u_{-1}-u_0-u_1-u_2-q-u_3-u_4-v.
\)
The vertices $u_{-1}$ and $u_0$ are forced, using two and one
private leaves, respectively.
The vertex $q$ has degree three and is therefore forced.
Make $v$ forced by two private leaves, and then apply
\Cref{lem:boolean_export} to $v$.
We denote the resulting exported terminal by $a$.

The branch producing $z$ is attached at $c_6$ by the path
$c_6-z_1-z_2-z_3-z,$
where $z_3$ is made forced by one private leaf and $z$ by two
private leaves.
The two logical branches are disjoint pendant subtrees attached
to the reference spine at the distinct vertices $c_3$ and $c_6$.

The resulting graph is a subcubic tree with 52 vertices,
including private leaves.
\begin{lem}
\label[lemma]{lem:implication_site}
Let $\lambda=\varphi(l)$.
A boundary labeling of $l,r,z,a$ extends to the implication
gadget if and only if $\varphi(r)=\lambda$
and $\operatorname{val}_{\lambda}(z)
\Longrightarrow
\operatorname{val}_{\lambda}(a)$.
Moreover, $l,z,a$ are $M$-type terminals, and $r$ is a $P$-type terminal.
\end{lem}

\begin{pf}
By complementation, assume $\varphi(l)=0$.
Since $l-c_1-c_2-c_3$ is a reversed Boolean wire of length one,
\Cref{lem:equality-wire} gives
$
  (\varphi(c_1),\varphi(c_2),\varphi(c_3))=(4,2,0).
$

We first analyze the $a$-branch.
Since $a_1$ and $c_2$ are at distance two through $c_3$,
we have $\varphi(a_1)\neq 2$.
Applying Table~\ref{tab:P4} to $c_3-a_1-a_2-q$ therefore gives
exactly
$
  (\varphi(a_1),\varphi(a_2),\varphi(q))=(4,2,0)
$
or $(3,1,4)$.

It remains to determine the possible value of $v$.
Since $u_{-1}$ and $u_0$ are adjacent forced vertices,
$
  \varphi(u_{-1})=4-\varphi(u_0).
$
Applying Table~\ref{tab:P4} to
$u_0-u_1-u_2-q$ and $q-u_3-u_4-v$, and using the
distance-two constraints at $u_0$ and $q$, gives the following.
For $(\varphi(a_2),\varphi(q))=(2,0)$, the two choices
$\varphi(u_0)=0,4$ yield respectively $\varphi(v)=4,0$.
For $(\varphi(a_2),\varphi(q))=(1,4)$, only
$\varphi(u_0)=4$ is possible, and it gives $\varphi(v)=4$.
Since the M-attachment preserves the value of $v$, the possible
states are exactly
\begin{equation}
\begin{array}{c|c|c|c}
\varphi(a_1)&\varphi(a_2)&\varphi(q)&\text{possible }\varphi(a)\\
\hline
4&2&0&0,4\\
3&1&4&4
\end{array}
\label{eq:table1}
\end{equation}

We next analyze the $z$-branch.
The two attachment states that arise below are
$
  (\varphi(c_6),\varphi(z_1))=(4,0)
$
and $(0,4)$.
In these two cases, Table~\ref{tab:P4} and the forced edge
$z_3z$ give
\begin{equation}
\begin{array}{c|c|c|c|c}
\varphi(c_6) & \varphi(z_1) & \varphi(z_2)
  & \varphi(z_3) & \varphi(z)\\
\hline
4 & 0 & 2 & 4 & 0\\
0 & 4 & 2 & 0 & 4
\end{array}
\label{eq:table2}
\end{equation}
In particular,
$\varphi(z_3)=4-\varphi(z)$, so $z$ is $M$-type.
The terminal $a$ is also $M$-type by
\Cref{lem:boolean_export}.

It remains to determine the possible spine states.
The three neighbors $c_2,c_4,a_1$ of the forced vertex $c_3$
must receive distinct labels.
Hence
$
  \{\varphi(c_4),\varphi(a_1)\}=\{3,4\}.
$
At the other end, $c_9$ and $r$ are forced and are at distance
two through $p$.
Hence
$
  \varphi(r)=4-\varphi(c_9).
$
Moreover, since $p$ is adjacent to both $c_9$ and $r$, we have
$\varphi(p)=2$.
Thus $\varphi(c_8)\neq2$, because $c_8$ and $p$ are at distance
two through $c_9$.

Applying Table~\ref{tab:P4} to the middle and exit blocks
$
  c_3-c_4-c_5-c_6
$
and
$
  c_6-c_7-c_8-c_9,
$
while also using
$
  \varphi(c_5)\neq\varphi(c_7)
$
because $c_5$ and $c_7$ are at distance two through $c_6$,
gives exactly the following two spine states:
\begin{equation}
\begin{array}{c|c|c|c|c}
(c_4,c_5,c_6) & (c_7,c_8,c_9) & a_1 & z_1 & r\\
\hline
(3,1,4) & (2,0,4) & 4 & 0 & 0\\
(4,2,0) & (3,1,4) & 3 & 4 & 0
\end{array}
\label{eq:table4}
\end{equation}
Here the values of $z_1$ are those appearing in
\Cref{eq:table2}.

Combining \Cref{eq:table1,eq:table2,eq:table4}, the possible
values of $(z,a,r)$ are exactly
$
  (0,0,0),\qquad
  (0,4,0),\qquad
  (4,4,0).
$
Thus, for $\lambda=\varphi(l)=0$, the logical terminals satisfy
exactly
$
  \operatorname{val}_{0}(z)
  \Longrightarrow
  \operatorname{val}_{0}(a),
$
and $\varphi(r)=\lambda$.
Each of these three boundary states is attained by the extensions
described above.

Complementing every label gives exactly the corresponding three
states when $\varphi(l)=4$.
Hence, for both values $\lambda=\varphi(l)\in\{0,4\}$,
we have
$
  \varphi(r)=\lambda
$
and
$
  \operatorname{val}_{\lambda}(z)
  \Longrightarrow
  \operatorname{val}_{\lambda}(a).
$

Finally, the first neighbor of $l$ has label
$4-\varphi(l)$, so $l$ is $M$-type.
As observed above, the unique nonprivate neighbor $p$ of $r$
has label $2$, so $r$ is $P$-type.
Together with the observations above, $z$ and $a$ are
$M$-type. \qed
\end{pf}



\subsection{Variable and clause modules}\label{sec:modules}
We now combine the preceding gadgets into the two types of modules
used in the reduction.

\subsubsection{Variable modules}
Let $x$ be a variable with occurrences
$o_1,\ldots,o_d$, where $d\leq 3$.
We construct a Boolean spine with designated terminals
$x_0,x_1,\ldots,x_d,x_{d+1}$, where $x_0$ is the state terminal
$x^\ast$.
Between each consecutive pair $x_{i-1}$ and $x_i$, we place a
Boolean wire of length 2, oriented with its P-type end at
$x_{i-1}$ and its M-type end at $x_i$.
All forced vertices internal to these Boolean wires are made forced
in the usual way. 
The end vertices $x_0$ and $x_{d+1}$ are made forced by private
leaves, while each $x_i$, $1\leq i\leq d$, becomes forced after
attaching the corresponding occurrence branch.

For each occurrence $o_i$, attach a branch at $x_i$.
If $o_i$ is positive, add the path $x_i-a_i-b_i-c_i-q_i,$
whereas if $o_i$ is negative, add the shorter path
$x_i-a_i-b_i-q_i.$
In either case, append a Boolean wire of length one
$q_i-r_i-s_i-e_i$ as an identity connection. The vertex $e_i$
is the M-type end of this wire and serves as the export terminal
for $o_i$.
In the final construction, it is connected to the corresponding
literal port of the clause module 
using an appropriate equality gadget constructed from \Cref{lem:equality-wire,lem:typed-equality}.
The vertices $q_i$ and $s_i$ are made forced by one private leaf each.
We call the resulting graph the \emph{variable module} of $x$.
\Cref{fig:variable-module} illustrates a variable module with three occurrences.

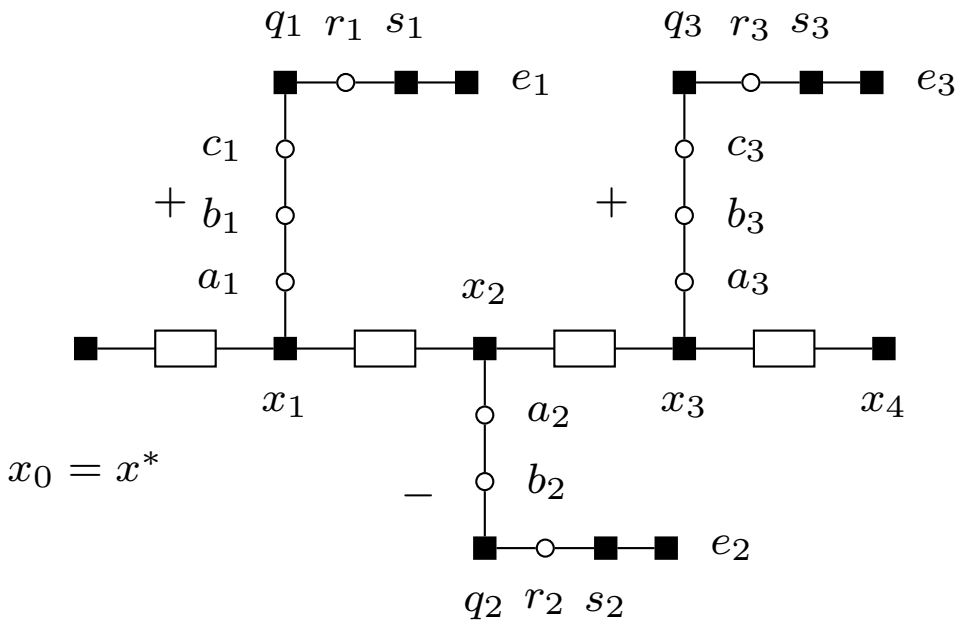
\begin{figure}[t]
\centering
\begin{tikzpicture}[
  x=0.40cm,y=0.44cm,
  free/.style={circle,draw,inner sep=0pt,minimum size=3.2pt},
  forced/.style={rectangle,draw,fill=black,inner sep=0pt,minimum size=4pt},
  txt/.style={font=\scriptsize},
  edge/.style={thin}
]

\node[forced] (x0) at (0,0) {};
\node[forced] (x1) at (3.3,0) {};
\node[forced] (x2) at (6.6,0) {};
\node[forced] (x3) at (9.9,0) {};
\node[forced] (x4) at (13.2,0) {};

\draw[edge] (x0) -- (x1);
\draw[edge] (x1) -- (x2);
\draw[edge] (x2) -- (x3);
\draw[edge] (x3) -- (x4);

\draw[fill=white] (-0.5+1.65, -0.27) rectangle (0.5+1.65, 0.27);
\draw[fill=white] (-0.5+4.95, -0.27) rectangle (0.5+4.95, 0.27);
\draw[fill=white] (-0.5+8.25,-0.27) rectangle (0.5+8.25,0.27);
\draw[fill=white] (-0.5+11.55,-0.27) rectangle (0.5+11.55,0.27);

\node[txt,below=13pt] at (x0.south) {$x_0=x^\ast$};
\node[txt,below=2pt]  at (x1.south) {$x_1$};
\node[txt,above=2pt]  at (x2.north) {$x_2$};
\node[txt,below=2pt]  at (x3.south) {$x_3$};
\node[txt,below=2pt]  at (x4.south) {$x_4$};

\node[free]   (a1) at (3.3,1) {};
\node[free]   (b1) at (3.3,2) {};
\node[free]   (c1) at (3.3,3) {};
\node[forced] (q1) at (3.3,4) {};
\node[free]   (r1) at (4.3,4) {};
\node[forced] (s1) at (5.3,4) {};
\node[forced] (e1) at (6.3,4) {};

\draw[edge] (x1)--(a1)--(b1)--(c1)--(q1)--(r1)--(s1)--(e1);

\node[txt,left=2pt]  at (a1.west) {$a_1$};
\node[txt,left=2pt]  at (b1.west) {$b_1$};
\node[txt,left=2pt]  at (c1.west) {$c_1$};
\node[txt,above=2pt] at (q1.north) {$q_1$};
\node[txt,above=2pt] at (r1.north) {$r_1$};
\node[txt,above=2pt] at (s1.north) {$s_1$};
\node[txt,right=2pt] at (e1.east) {$e_1$};

\node[txt] at (1.4,2.2) {$+$};

\node[free]   (a2) at (6.6,-1) {};
\node[free]   (b2) at (6.6,-2) {};
\node[forced] (q2) at (6.6,-3) {};
\node[free]   (r2) at (7.6,-3) {};
\node[forced] (s2) at (8.6,-3) {};
\node[forced] (e2) at (9.6,-3) {};

\draw[edge] (x2)--(a2)--(b2)--(q2)--(r2)--(s2)--(e2);

\node[txt,right=2pt] at (a2.east) {$a_2$};
\node[txt,right=2pt] at (b2.east) {$b_2$};
\node[txt,below=2pt] at (q2.south) {$q_2$};
\node[txt,below=2pt] at (r2.south) {$r_2$};
\node[txt,below=2pt] at (s2.south) {$s_2$};
\node[txt,right=2pt] at (e2.east) {$e_2$};

\node[txt] at (5.5,-2.2) {$-$};

\node[free]   (a3) at (9.9,1) {};
\node[free]   (b3) at (9.9,2) {};
\node[free]   (c3) at (9.9,3) {};
\node[forced] (q3) at (9.9,4) {};
\node[free]   (r3) at (11.0,4) {};
\node[forced] (s3) at (12.0,4) {};
\node[forced] (e3) at (13.0,4) {};

\draw[edge] (x3)--(a3)--(b3)--(c3)--(q3)--(r3)--(s3)--(e3);

\node[txt,right=2pt] at (a3.east) {$a_3$};
\node[txt,right=2pt] at (b3.east) {$b_3$};
\node[txt,right=2pt] at (c3.east) {$c_3$};
\node[txt,above=2pt] at (q3.north) {$q_3$};
\node[txt,above=2pt] at (r3.north) {$r_3$};
\node[txt,above=2pt] at (s3.north) {$s_3$};
\node[txt,right=2pt] at (e3.east) {$e_3$};

\node[txt] at (8.7,2.2) {$+$};

\end{tikzpicture}

\caption{
A variable module with three occurrences,
two positive and one negative. Each rectangular box on
the spine represents an identity connection realized by
a Boolean wire of length 2. Filled squares denote forced
vertices; private leaves are omitted for readability.
}
\label{fig:variable-module}
\end{figure}

\begin{lem}
\label[lemma]{lem:variable-module}
Let $e_i$ be the export terminal corresponding to an occurrence
$o_i$ of $x$.  Every extension of the variable module satisfies
\[
  \varphi(e_i)=
  \begin{cases}
    \varphi(x^\ast), & \text{if $o_i$ is positive},\\
    4-\varphi(x^\ast), & \text{if $o_i$ is negative},
  \end{cases}
  \quad i=1,\ldots,d.
\]
Both choices $\varphi(x^\ast)\in\{0,4\}$ admit an extension.
\end{lem}

\begin{pf}
By \Cref{lem:equality-wire}, all vertices
$x_0,x_1,\ldots,x_{d+1}$ receive the same label.
Moreover, at every occurrence vertex $x_i$, its two neighbors on
the spine receive labels $4-\varphi(x_i)$ and $2$, respectively.

Suppose first that $\varphi(x_i)=0$.
The first vertex $a_i$ of the occurrence branch is the third
neighbor of $x_i$.  Since the three neighbors of $x_i$ must have
distinct labels, we obtain $\varphi(a_i)=3$.
For a positive occurrence, propagation along the branch is then
forced as $0,3,1,4,0$
on $  x_i,a_i,b_i,c_i,q_i.$
Hence $\varphi(q_i)=0$.
For a negative occurrence, the corresponding propagation is
$  0,3,1,4$
on
$  x_i,a_i,b_i,q_i,$
and hence $\varphi(q_i)=4$.
The case $\varphi(x_i)=4$ is obtained by complementing all labels.

Finally, the path $q_i-r_i-s_i-e_i$ is a length-one equality
wire, so $\varphi(e_i)=\varphi(q_i)$.  Consequently a positive
occurrence exports $\varphi(x^\ast)$ and a negative occurrence
exports $4-\varphi(x^\ast)$.

Conversely, the label sequences displayed above, together with
the equality-wire assignments on the spine and on 
the final Boolean wires of the occurrence branches, give an extension for every occurrence
simultaneously.  Complementing all labels gives the extension for
the other value of $x^\ast$. \qed
\end{pf}

\subsubsection{Clause modules}\label{sec:clause_module}

We next combine the preceding gadgets into clause modules.
At the Boolean level, the construction simply replaces each OR clause
by constraints of the two types introduced above, namely NAE and
implication.
\Cref{fig:clause-modules} shows representative schematic arrangements for
monotone and mixed three-literal clauses.

Consider first a three-literal clause $C=\alpha\lor\beta\lor\gamma.$
Introduce one auxiliary Boolean value $y$ and impose
$\operatorname{NAE}(\alpha,\beta,y)\wedge (y\Rightarrow\gamma).$
These two constraints can be satisfied simultaneously if and only if
$\alpha\lor\beta\lor\gamma$ is true.
Indeed, if $\gamma=0$, the implication forces $y=0$, and then
$\operatorname{NAE}(\alpha,\beta,0)$ holds exactly when at least one
of $\alpha,\beta$ is true.
If $\gamma=1$, the implication is automatically satisfied, and $y$
can always be chosen so that
$\operatorname{NAE}(\alpha,\beta,y)$ holds.

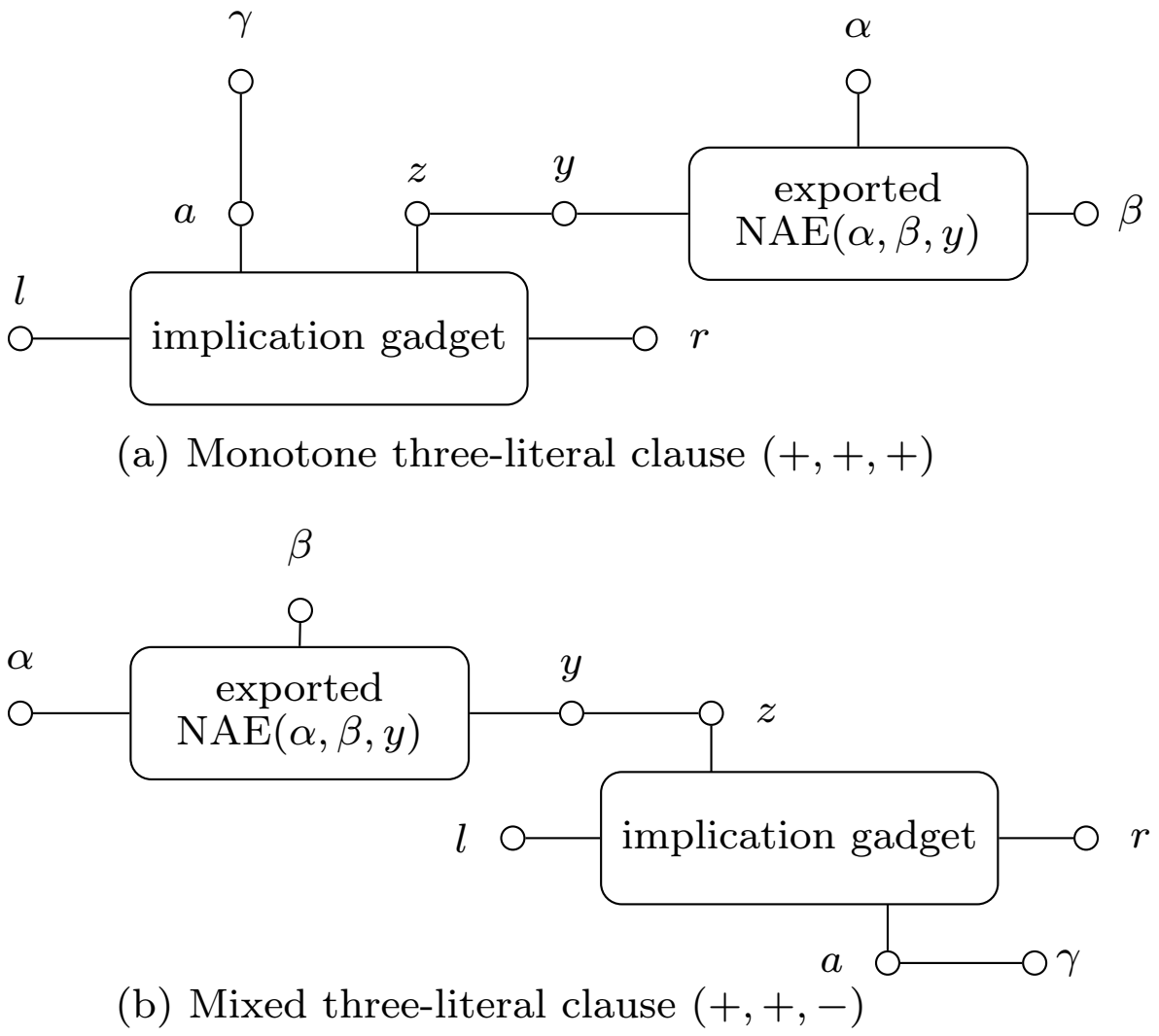
\begin{figure}[t]
\centering
\begin{tikzpicture}[
  box/.style={
    draw, rounded corners,
    minimum width=2.7cm,
    minimum height=0.9cm,
    align=center
  },
  naebox/.style={
    draw, rounded corners,
    minimum width=2.3cm,
    minimum height=0.9cm,
    align=center
  },
  port/.style={
    circle, draw, fill=white,
    inner sep=0pt, minimum size=4.5pt
  }
]


\node[anchor=west] at (0,2.6)
  {(a) Monotone three-literal clause $(+,+,+)$};

\node[box] (impA) at (1.6,3.4) {implication gadget};

\node[port] (lA) at (-0.5,3.4) {};
\node[above] at (lA.north) {$l$};
\node[port] (rA) at (3.75,3.4) {};
\node[right=2pt] at (rA.east) {$r$};

\draw (lA) -- (impA.west);
\draw (impA.east) -- (rA);

\node[port] (aA) at (1.0,4.25) {};
\node[left=2pt] at (aA.west) {$a$};
\draw (1.0,3.85) -- (aA);

\node[port] (gammaA) at (1.0,5.15) {};
\node[above=2pt] at (gammaA.north) {$\gamma$};
\draw (aA) -- (gammaA);

\node[port] (zA) at (2.2,4.25) {};
\node[above=2pt] at (zA) {$z$};
\draw (2.2,3.85) -- (zA);

\node[naebox] (naeA) at (5.2,4.25)
  {exported\\[-1pt] $\operatorname{NAE}(\alpha,\beta,y)$};

\node[port] (yA) at (3.2,4.25) {};
\node[above=2pt] at (yA) {$y$};
\draw (naeA.west) -- (yA) -- (zA);

\node[port] (alphaA) at (5.2,5.15) {};
\node[above=2pt] at (alphaA.north) {$\alpha$};
\node[port] (betaA) at (6.75,4.25) {};
\node[right=2pt] at (betaA) {$\beta$};

\draw (alphaA) -- (naeA.north);
\draw (betaA)  -- (naeA.east);


\node[anchor=west] at (0,-1.15)
  {(b) Mixed three-literal clause $(+,+,-)$};

\node[box] (impB) at (4.8,0) {implication gadget};

\node[port] (lB) at (2.85,0) {};
\node[left=2pt] at (lB.west) {$l$};
\node[port] (rB) at (6.75,0) {};
\node[right=2pt] at (rB.east) {$r$};

\draw (lB) -- (impB.west);
\draw (impB.east) -- (rB);

\node[port] (zB) at (4.2,0.85) {};
\node[right=2pt] at (zB.east) {$z$};
\draw (4.2,0.45) -- (zB);

\node[naebox] (naeB) at (1.4,0.85)
  {exported\\[-1pt] $\operatorname{NAE}(\alpha,\beta,y)$};
\node[port] (yB) at (3.25,0.85) {};
\node[above=2pt] at (yB) {$y$};
\draw (naeB.east) -- (yB) -- (zB);

\node[port] (alphaB) at (-0.5,0.85) {};
\node[above=2pt] at (alphaB.north) {$\alpha$};
\node[port] (betaB) at (1.405,1.55) {};
\node[above=2pt] at (betaB.north) {$\beta$};

\draw (alphaB) -- (naeB.west);
\draw (betaB)  -- (naeB.north);

\node[port] (aB) at (5.4,-0.85) {};
\node[left=2pt] at (aB.west) {$a$};
\draw (5.4,-0.45) -- (aB);

\node[port] (gammaB) at (6.4,-0.85) {};
\node[right] at (gammaB) {$\gamma$};
\draw (aB) -- (gammaB);

\end{tikzpicture}

\caption{
Schematic structures of three-literal clause modules:
(a) a monotone clause and (b) a mixed clause.
The connection between $a$ and $\gamma$ represents a Boolean wire.
The vertically reflected drawings represent the opposite sign patterns.
}
\label{fig:clause-modules}
\end{figure}

To realize these two constraints, take an implication gadget with
carrier terminals $l,r$ and logical terminals $z,a$, together with an
exported NAE gadget with terminals $\alpha,\beta,y$.  Connect $y$
to $z$ using the appropriate equality gadget constructed using 
\Cref{lem:equality-wire,lem:typed-equality}, 
and extend $a$ by a Boolean wire to expose an M-type literal port $\gamma$.
The carrier terminals $l$ and $r$ remain exposed.  Thus the unique $l$--$r$ path of the implication
gadget passes through the clause module, while the NAE gadget and
the three literal ports are attached through its logical branches.
We call the resulting graph a three-literal clause module.
Its literal ports $\alpha,\beta,\gamma$ are all M-type.
See \Cref{fig:clause-modules}. For a mixed clause, we choose $\gamma$ as the unique literal whose sign differs from the other two.  
For a monotone clause, we choose the leftmost
literal in the prescribed port order as $\gamma$.

For a two-literal clause $C=\alpha\vee\beta$, use
$\alpha\vee\beta\Leftrightarrow((\neg\alpha)\Rightarrow\beta)$.
Take an implication gadget with carrier terminals $l,r$ and logical
terminals $z,a$. 
Delete one private leaf of $z$, introduce a forced terminal $\alpha$ and the path $z-d-\alpha$, and use $a$ as the literal port $\beta$.
Since $d$ has label $2$, the terminal $\alpha$ is P-type.
Again, $l$ and $r$ remain exposed carrier terminals.

Thus every clause module has two exposed carrier terminals $l,r$.
The spine of the implication gadget forms the $l$--$r$ path, while all literal ports belong
to subtrees attached to this path.
The literal ports
retain their natural types: the three ports of a
three-literal clause are M-type, while a two-literal clause has a
P-type $\alpha$-port and an M-type $\beta$-port.
We have therefore proved the following.
\begin{lem}
\label[lemma]{lem:clause-module}
Let $\lambda=\varphi(l)$. A boundary labeling of a clause module
extends to a $4$-$L(2,1)$-labeling if and only if
$\varphi(r)=\lambda$ and the corresponding clause is satisfied
when each literal port $x$ is interpreted by $\mathrm{val}_\lambda(x)$.
\end{lem}

\subsection{Planar construction and correctness}
\label{sec:const_correct}

Let $(\Phi,\kappa)$ be an instance of Sided Linked Planar
3-SAT-3. We index the clauses and variables according to their order in the
embedding. Arrange the clause modules along a common horizontal carrier, in the order
$C_1,\ldots,C_m$, and place the variable modules to their right
in the order $x_1,\ldots,x_n$; see \Cref{fig:rainbow-routing}.

For each $i=1,\ldots,m-1$, connect the right carrier terminal
$r_i$ to the left carrier terminal $l_{i+1}$ by a Boolean wire.
By \Cref{lem:implication_site}, $r_i$ is P-type and $l_{i+1}$
is M-type.  Identify $r_i$ with the M-type end of the wire
and $l_{i+1}$ with its P-type end, deleting the appropriate
private leaves at the joined terminals.  The length of the Boolean
wire will be fixed in \Cref{sec:UDG}.  If
$\varphi(l_i)=\lambda$, then \Cref{lem:implication_site} gives
$\varphi(r_i)=\lambda$, and \Cref{lem:equality-wire} gives
$\varphi(l_{i+1})=\lambda$.
Hence all left carrier terminals receive the same value.
Since the connecting wires contain no logical terminal, the
clause constraints remain independent.

Route positive and negative incidences on opposite sides of
the carrier. 
Within each module, the occurrence ports on each side
are ordered from left to right by decreasing indices
of their opposite endpoints.
For a variable module, the two sign-specific orders
can be interleaved arbitrarily while preserving
each order.
By the boundary order fixed in Section~3.1,
the endpoint pairs of incidences of the same sign do not
alternate.  Their intervals are therefore nested,
and can be drawn as pairwise non-crossing arches.  Let
$\lambda\in\{0,4\}$ denote the common value at the left carrier
terminals; as before, $\lambda$ represents false and
$4-\lambda$ represents true.

\begin{lem}
\label[lemma]{lem:reduction-correctness}
The formula $\Phi$ is satisfiable if and only if
$H_\Phi$ admits a $4$-$L(2,1)$-labeling.
\end{lem}

\begin{pf}
Suppose first that $\Phi$ is satisfiable, and fix a satisfying
assignment.  Choose $\lambda\in\{0,4\}$ as the common carrier value.
For each variable $x$, set $\varphi(x^*)=\lambda$ if $x$ is false
and $\varphi(x^*)=4-\lambda$ if $x$ is true.
By \Cref{lem:variable-module}, every export terminal represents the
truth value of the corresponding literal.
Using \Cref{lem:equality-wire,lem:typed-equality}, extend all incidence connections so
that the same values appear at the corresponding literal ports.
Since every clause is satisfied, \Cref{lem:clause-module} extends
every clause module with
$\varphi(l_i)=\varphi(r_i)=\lambda$.
By \Cref{lem:equality-wire}, each Boolean wire connecting
$r_i$ to $l_{i+1}$ extends while preserving this value.
Thus the labeling extends to all of $H_\Phi$.

Conversely, suppose that $H_\Phi$ admits a
$4$-$L(2,1)$-labeling.
By the carrier construction in Section~3.4, all left carrier
terminals have the same value $\lambda\in\{0,4\}$.
Set a variable $x$ to false if $\varphi(x^*)=\lambda$ and to true
otherwise.
By \Cref{lem:variable-module}, the export terminals represent
exactly the corresponding literal values, and the equality
connections preserve these values at the clause modules.
\Cref{lem:clause-module} therefore implies that every clause is
satisfied.
Hence $\Phi$ is satisfiable.
\qed
\end{pf}

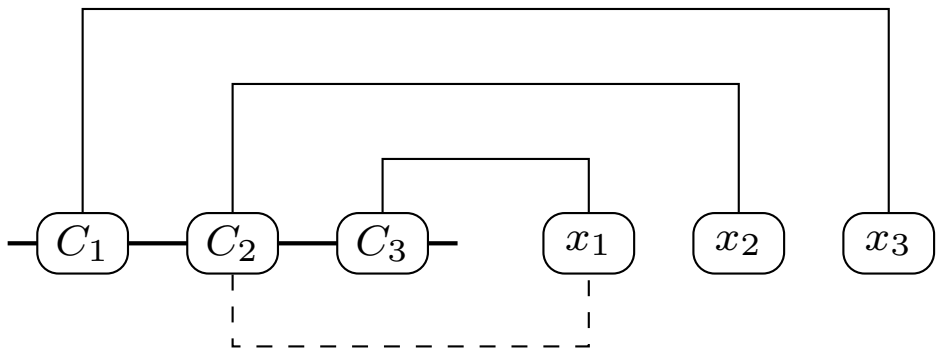
\begin{figure}[t]
\centering
\begin{tikzpicture}[
  x=0.62cm,y=0.62cm,
  every node/.style={font=\scriptsize},
  clause/.style={
    draw,
    rounded corners,
    fill=white,
    inner sep=1.2pt,
    minimum width=6mm,
    minimum height=4mm
  },
  var/.style={
    draw,
    rounded corners,
    fill=white,
    inner sep=1.2pt,
    minimum width=6mm,
    minimum height=4mm
  },
    posroute/.style={thin},
    negroute/.style={thin,dashed}
]

\draw[thick] (0,0) -- (4.8,0);

\node[clause] (c1) at (0.8,0) {$C_1$};
\node[clause] (c2) at (2.4,0) {$C_2$};
\node[clause] (c3) at (4.0,0) {$C_3$};

\node[var] (x3) at (6.2,0) {$x_1$};
\node[var] (x2) at (7.8,0) {$x_2$};
\node[var] (x1) at (9.4,0) {$x_3$};

\draw[posroute]
  (c3.north) -- ++(0,0.45) -- (4.0,0.9) -- (6.2,0.9) -- (x3.north);
\draw[posroute]
  (c2.north) -- ++(0,0.45) -- (2.4,1.7) -- (7.8,1.7) -- (x2.north);
\draw[posroute]
  (c1.north) -- ++(0,0.45) -- (0.8,2.5) -- (9.4,2.5) -- (x1.north);

\draw[negroute]
  (c2.south) -- ++(0,-0.45) -- (2.4,-1.1) -- (6.2,-1.1) -- (x3.south);

\end{tikzpicture}
\caption{
Schematic routing in the global construction.
Clause modules lie on the carrier and variable modules are placed
to their right. Positive and negative incidences are routed on
opposite sides.
}
\label{fig:rainbow-routing}
\end{figure}

\section{Unit Disk Representation}
\label{sec:UDG}
We now realize the planar construction of \Cref{sec:const_correct} as a unit disk graph.  
All vertices are placed on the square grid $0.9\mathbb Z^2$,
and the fixed gadgets and modules are drawn rectilinearly as in the
preceding figures.  The only local configurations requiring explicit checks are
right-angle turns of Boolean wires and the neighborhoods where
wires meet fixed components.  All longer connections are routed by Boolean
wires along rectilinear grid paths, and sufficiently separated parts
cannot create unintended edges.  We first establish this routing
principle, then realize the fixed components, and finally assemble the
global construction.

\subsection{Local grid routing}
\label{subsec:grid-routing}

Two distinct grid points are at distance at most one if and only if
they are horizontal or vertical neighbors.
Thus, a placement on the grid is an induced unit disk representation
whenever the occupied pairs of neighboring grid points are exactly the
edges of the graph.

Private leaves are placed at neighboring grid points of their parents,
chosen so that each private leaf has no occupied neighboring grid point
other than its parent.
Thus a forced vertex with two nonprivate neighbors uses one such
private leaf, while a forced vertex with one nonprivate neighbor uses
two.

Consider a Boolean wire
$
  z_0-p_1-m_1-z_1-\cdots-p_r-m_r-z_r.
$
Its vertices are placed consecutively along a rectilinear grid path.
Along a straight portion, the private leaves of each consecutive
forced pair $m_i,z_i$ are placed on opposite sides of the path.
We route Boolean wires so that distinct turns and terminal joins are separated by at least eight grid edges along the path. Consequently, the neighborhood of each turn contains only one change of direction and can be checked independently. 

A turn may occur at a vertex of type $z_i$, $p_i$, or $m_i$
in the repeating pattern of a Boolean wire.
Figure~\ref{fig:boolean-wire-turns} shows valid private-leaf
placements for a left-to-up turn in each of the three cases.
Rotations and reflections give all other turn orientations.
Away from these local neighborhoods, we use the straight placement
described above.

\begin{figure}[t]
\centering
\begin{tikzpicture}[
x=4.0mm,y=4.0mm,
vtx/.style={
  circle,draw,
  inner sep=0pt,
  minimum size=1.2mm,
  line width=.35pt
},
forced/.style={
  rectangle,draw,fill=black,
  inner sep=0pt,
  minimum size=1.4mm,
  line width=.35pt
},
leaf/.style={
  circle,draw,
  inner sep=0pt,
  minimum size=1.0mm,
  line width=.3pt
},
lab/.style={font=\tiny},
]

\begin{scope}[xshift=0cm]
\node[forced] (zm) at (-3,0) {};
\node[vtx]    (p0) at (-2,0) {};
\node[forced] (m0) at (-1,0) {};
\node[forced,label={[lab]below:$z_i$}] (z0) at (0,0) {};
\node[vtx]    (p1) at (0,1) {};
\node[forced] (m1) at (0,2) {};
\node[forced] (z1) at (0,3) {};
\draw (zm)--(p0)--(m0)--(z0)--(p1)--(m1)--(z1);

\node[leaf] (l1) at (-1,-1) {};
\node[leaf] (l2) at (1,0) {};
\node[leaf] (l3) at (1,2) {};
\node[leaf] (l4) at (-1,3) {};
\draw (m0)--(l1) (z0)--(l2) (m1)--(l3) (z1)--(l4);

\node[font=\scriptsize] at (-1.2,-2.0) {(a) turn at $z_i$};
\end{scope}

\begin{scope}[xshift=3.0cm]
\node[vtx]    (pm) at (-3,0) {};
\node[forced] (mm) at (-2,0) {};
\node[forced] (zm) at (-1,0) {};
\node[vtx,label={[lab]below:$p_i$}] (p0) at (0,0) {};
\node[forced] (m0) at (0,1) {};
\node[forced] (z0) at (0,2) {};
\node[vtx]    (p1) at (0,3) {};
\draw (pm)--(mm)--(zm)--(p0)--(m0)--(z0)--(p1);

\node[leaf] (l1) at (-2,1) {};
\node[leaf] (l2) at (-1,-1) {};
\node[leaf] (l3) at (1,1) {};
\node[leaf] (l4) at (-1,2) {};
\draw (mm)--(l1) (zm)--(l2) (m0)--(l3) (z0)--(l4);

\node[font=\scriptsize] at (-1.2,-2.0) {(b) turn at $p_i$};
\end{scope}

\begin{scope}[xshift=6.0cm]
\node[forced] (mm) at (-3,0) {};
\node[forced] (zm) at (-2,0) {};
\node[vtx]    (p0) at (-1,0) {};
\node[forced,label={[lab]right:$m_i$}] (m0) at (0,0) {};
\node[forced] (z0) at (0,1) {};
\node[vtx]    (p1) at (0,2) {};
\node[forced] (m1) at (0,3) {};
\node[forced] (z1) at (0,4) {};
\draw (mm)--(zm)--(p0)--(m0)--(z0)--(p1)--(m1)--(z1);

\node[leaf] (l1) at (-3,1) {};
\node[leaf] (l2) at (-2,-1) {};
\node[leaf] (l3) at (0,-1) {};
\node[leaf] (l4) at (1,1) {};
\node[leaf] (l5) at (1,3) {};
\node[leaf] (l6) at (-1,4) {};
\draw
(mm)--(l1)
(zm)--(l2)
(m0)--(l3)
(z0)--(l4)
(m1)--(l5)
(z1)--(l6);

\node[font=\scriptsize] at (-1.2,-2.0) {(c) turn at $m_i$};
\end{scope}

\end{tikzpicture}

\caption{
Valid local placements for a Boolean wire turning from left to up.
Filled squares denote forced vertices, ordinary circles denote
nonforced vertices, and pendant circles denote private leaves.
Rotations and reflections give all other turn orientations.
}
\label{fig:boolean-wire-turns}
\end{figure}
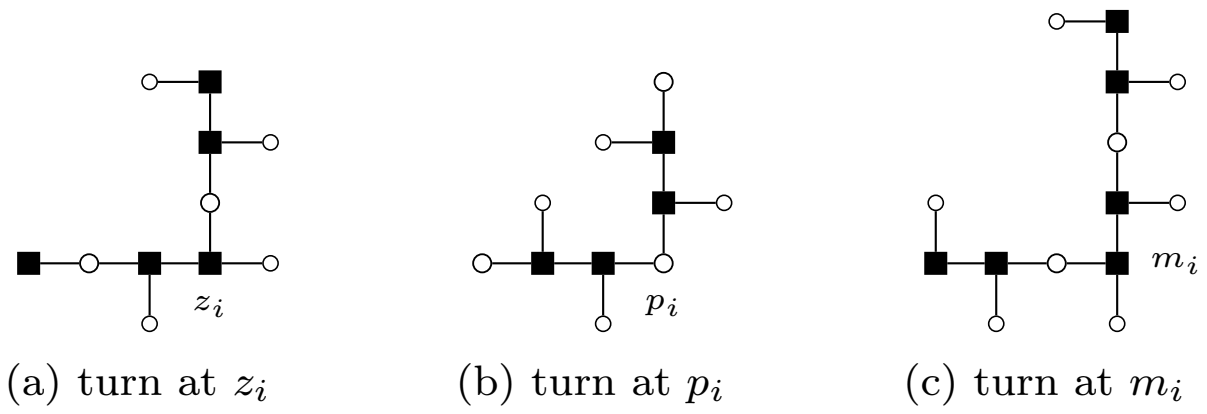

We also use ordinary joins between Boolean wires and fixed components
at forced terminals.
At such a join, delete the private leaves attached to the two
terminals, identify the terminals, and add one private leaf at a
neighboring grid point so that the identified vertex remains forced.
The wire is oriented so that the identified interfaces have
complementary types P and M.
Any join not having this standard local form is included in the fixed
representation in Section~4.2.

\begin{obs}
\label{obs:grid-routing}
 A Boolean wire can be drawn along any rectilinear grid
path whose number of grid edges is divisible by three, provided that
distinct turns and terminal joins are separated by at least eight grid
edges along the path and that any two non-leaf vertices that neither lie
on a common straight portion nor belong to a common turn or terminal-join
neighborhood have coordinate separation at least four grid units in some
direction. The resulting drawing is an induced unit disk representation, and its endpoints retain their usual P- and M-types.
\end{obs}

Indeed, straight portions follow immediately from the grid spacing,
and 
the three configurations in Figure~\ref{fig:boolean-wire-turns}
check the only additional interactions around a turn. 
The standard terminal join is checked in the same way.
The eight-edge buffers separate distinct turn and join neighborhoods.
For every remaining pair, a private leaf can reduce a coordinate gap
by at most one grid unit at each end, leaving distance at least
$
  4(0.9)-2(0.9)=1.8>1.
$
Finally, the order of the wire vertices and the set of forced vertices
are unchanged, so the endpoint types follow from \Cref{lem:equality-wire}.

\subsection{Fixed representations}
\label{subsec:fixed-representations}
We next realize the fixed gadgets and modules used in the reduction.
Only interactions not covered by \Cref{obs:grid-routing} need separate
checks.  Coordinates in this subsection are given in grid units.

The basic gadgets of Figure~1 admit grid representations with all
private leaves placed at unused cardinal neighbors.  For the P--P
connector, which is the only case requiring a modification of the
drawing in Figure~1, place $x_P,p,c,x_M$ at
$(0,0)$, $(1,0)$, $(2,0)$, $(2,-1)$ and
$e_1,e_2,x_E,m',p',y_P$ at
$(2,1)$, $(3,1)$, $(4,1)$, $(5,1)$, $(6,1)$, $(7,1)$.
The required private leaves can then be placed at unused cardinal
neighbors, and direct inspection shows that the placement is induced.

The implication gadget is realized by the four poses of
\Cref{fig:implication-gadget}, with the reference spine horizontal.
The required private leaves can be placed at unused cardinal neighbors
in all four poses.  Similarly, the variable module and the exported
NAE gadget are realized by the rectilinear layouts of Figures~3 and~1,
respectively; distinct occurrence branches are spaced six grid units
apart.  All exposed terminals retain the types established in
Section~3.

For each clause module, place its fixed components in disjoint
constant-size grid boxes and connect them by rectilinear equality
connections.
In the UU pose, both branches initially proceed eastward.
The upper branch turns north first, followed sufficiently
far to the east by the lower branch.
In the UD pose, the upper branch proceeds directly
northward, while the lower branch proceeds eastward
before turning south.
In the UU pose, the initial horizontal portions of the
outgoing wires may run parallel to each other and to
the carrier at a distance of three grid units.
To avoid unintended adjacencies between private leaves,
we place the leaves of forced vertices in the same
column on the same side of their respective paths.
For a two-literal clause, this requires reversing
the leaf orientations on the wire leaving the P-type
literal port.
The DD and DU poses are treated by reflection.

Outside these local departure neighborhoods,
since the connection graph is a fixed tree, the boxes
and routes can be chosen to satisfy the conditions of
\Cref{obs:grid-routing}, with every Boolean-wire portion
having a number of grid edges divisible by three.
Hence, every clause module fits in a constant-size
rectangle and exposes its literal ports in the
prescribed order and directions.
Fix these finitely many local layouts, including their
departure neighborhoods, once and for all.

Finally, choose a sufficiently large constant $T\equiv 11\pmod 3$
so that consecutive fixed clause regions are four-grid separated,
and place consecutive implication gadgets at origins $(Ti,0)$.
The right carrier terminal is $11$ grid units from its origin, so the
distance to the next left carrier terminal is $T-11$ grid edges.
Hence, consecutive clause modules can be joined by a straight Boolean
wire of length $(T-11)/3$, with its M-type end at $r_i$ and its P-type
end at $l_{i+1}$.  Outside the fixed clause regions, these carrier
wires are four-grid separated from the rest of the construction.

\begin{lem}
\label[lemma]{lem:fixed-representations}
The variable and clause modules, together with the carrier,
admit an induced unit disk representation on $0.9\mathbb Z^2$
with the prescribed terminal types and departure directions,
in which distinct clause regions are four-grid separated.
\end{lem}

\begin{pf}
The fixed layouts of Section~4.2 give the prescribed terminal types
and departure directions.  Distinct clause regions are four-grid
separated by the chosen spacing of the fixed boxes.  
All remaining connections are rectilinear Boolean wires, and any two
nonleaf vertices not covered by the same fixed layout, straight-wire
portion, turn neighborhood, or terminal-join neighborhood are four-grid
separated.
Thus \Cref{obs:grid-routing} gives an induced unit disk representation.
The terminal types follow from Lemmas~4, 6, and~9 and the module
constructions. \qed
\end{pf}

\subsection{Global composition}
\label{subsec:global-composition}
It remains to realize the incidence routing described in
Section~3.4. Place the carrier with its clause modules and the
variable modules according to Lemma~13. The literal ports are arranged
in the order induced by the planar embedding. For incidences of one
sign, the corresponding intervals are therefore disjoint or nested.
We route them by rectilinear arches, assigning successively more
distant horizontal levels to nested intervals. Positive and negative
incidences use opposite sides of the carrier.

Different routing levels are spaced sufficiently far apart to
accommodate the constant-size connector and detour neighborhoods
while maintaining four-grid separation between nonincident portions.
Each turn, terminal join, and fixed
connector is given at least eight straight grid edges of clearance.
We also reserve a sufficiently wide vertical strip between the clause
and variable blocks for the constant-size connectors and the length
adjustments described below.

Each variable export is M-type, while a clause literal port has the
natural type specified in Section~3.3.2. We connect the two ports by
an equality connection using \Cref{lem:equality-wire,lem:typed-equality}. If the clause port is P-type,
one Boolean wire suffices. If it is M-type, place one P--P connector
in the reserved strip and join each component port to it by a Boolean
wire. Thus every terminal identification is between complementary
P- and M-type interfaces.

Each Boolean-wire portion must use a number of grid edges divisible
by three. For each portion, reserve a horizontal subpath of twelve
grid edges and, if necessary, replace it by a detour that goes $b$
grid edges vertically, twelve grid edges horizontally, and then $b$
grid edges back, where $b\in\{12,13,14\}$. This adds $24$, $26$, or
$28$ edges, respectively, and hence allows any required residue modulo
three. The reserved regions are chosen so that all new turns satisfy
the eight-edge buffers and the four-grid separation condition of
\Cref{obs:grid-routing}. 
If the clause port is $M$-type, the two Boolean-wire portions are
adjusted independently.

\begin{lem}
\label[lemma]{lem:global-representation}
Let $N=m+n+1$. The graph $H_\Phi$ has an induced unit disk
representation on $0.9\mathbb Z^2$ that can be constructed in
polynomial time. The representation is planar, bipartite, and has maximum degree three. Moreover, it has $O(N^2)$ vertices and
uses coordinates of $O(\log N)$ bits.
\end{lem}

\begin{pf}
By Lemma~13, the carrier with all clause modules and all variable
modules already has an induced unit disk representation. Each
incidence connection consists of one or two rectilinear Boolean wires
and, when necessary, one P--P connector. Its turns, terminal joins,
connector neighborhood, and length-adjustment regions are covered by
the local configurations above. Every remaining pair of nonleaf
vertices is separated by at least four grid units in one coordinate.
Hence \Cref{obs:grid-routing} implies that the complete placement is an induced
unit disk representation on $0.9\mathbb Z^2$.

Since two vertices on this grid are adjacent exactly when their grid
points are horizontal or vertical neighbors, scaling the coordinates
by $10/9$ identifies $H_\Phi$ with an induced subgraph of the square
grid. It is therefore planar and bipartite, and in particular
triangle-free.

At each terminal identification, the private leaves of the two
terminals are replaced by the incident connection and one private
leaf, so the identified vertex still has degree three. All other
vertices have degree at most three.

There are $O(N)$ clauses, variables, and incidences. All fixed gadgets,
carrier wires, connectors, and length-adjustment regions have constant
size. The drawing uses $O(N)$ routing levels and has width and height
$O(N)$. Each incidence connection therefore has $O(N)$ grid edges,
and there are $O(N)$ such connections. Hence $H_\Phi$ has $O(N^2)$
vertices.

All coordinates are integer multiples of $0.9$ and have absolute
value $O(N)$. Their rational representations therefore require
$O(\log N)$ bits, and the construction is polynomial-time computable.
\qed
\end{pf}

\noindent\textbf{Proof of Theorem~\ref{thm:main}}. \\ 
Membership in NP is immediate, since a proposed
$4$-$L(2,1)$-labeling can be checked in polynomial time.

For hardness, given an instance $(\Phi,\kappa)$ of Sided Linked Planar
3-SAT-3, construct $H_\Phi$ as in Section~3 and its unit disk
representation as above.
By \Cref{lem:global-representation}, this takes polynomial time.
By \Cref{lem:reduction-correctness}, $\Phi$ is satisfiable if and only if
$H_\Phi$ admits a $4$-$L(2,1)$-labeling.
Hence the problem is NP-hard and therefore NP-complete. \qed

\begin{cor}
The $4$-$L(2,1)$-labeling problem is NP-complete
even for subcubic grid graphs.
\end{cor}

Here, a grid graph is a finite induced subgraph of the
infinite square grid. Every grid graph is a bipartite
penny graph, that is, a bipartite contact graph of
congruent disks with pairwise disjoint interiors.
Since every penny graph is both a matchstick graph
and a unit disk graph, the hardness result also holds
for these graph classes, even under the restriction
of maximum degree three.

Furthermore, every grid graph is 2-degenerate,
since a vertex minimizing the sum of its coordinates
has degree at most two in any nonempty induced subgraph.
Thus, the problem remains NP-complete even for
2-degenerate subcubic bipartite planar graphs.


\small
\bibliographystyle{elsarticle-num-names-alpha}
\bibliography{l21udg}

\end{document}